\documentclass[12pt]{article}

\usepackage{mathrsfs}
\usepackage[T1]{fontenc}
\usepackage{mathpazo}
\usepackage{setspace}
\usepackage{amsfonts}
\usepackage{amssymb}
\usepackage{amsmath}
\usepackage{esint}                   
\usepackage{epsfig}
\usepackage{pifont}
\usepackage{latexsym}
\usepackage{color}
\usepackage{graphicx}
\usepackage{caption}
\usepackage{hyperref}
\usepackage{nicefrac}
\usepackage[latin1]{inputenc}
\usepackage{pstricks}
\usepackage{slashed}
\usepackage{multirow}

\def\hybrid{\topmargin -30pt    \oddsidemargin 0pt 
        \headheight 0pt \headsep 0pt
        \textwidth 6.25in       
        \textheight 9.5in       
        \marginparwidth .875in
        \parskip 5pt plus 1pt   \jot = 1.5ex}

\hybrid

\def\baselinestretch{1.2}

\catcode`\@=11

\def\marginnote#1{}
\newcount\hour
\newcount\minute
\newtoks\amorpm
\hour=\time\divide\hour by60
\minute=\time{\multiply\hour by60 \global\advance\minute by-\hour}
\edef\standardtime{{\ifnum\hour<12 \global\amorpm={am}%
        \else\global\amorpm={pm}\advance\hour by-12 \fi
        \ifnum\hour=0 \hour=12 \fi
        \number\hour:\ifnum\minute<10 0\fi\number\minute\the\amorpm}}
\edef\militarytime{\number\hour:\ifnum\minute<10 0\fi\number\minute}

\def\draftlabel#1{{\@bsphack\if@filesw {\let\thepage\relax
   \xdef\@gtempa{\write\@auxout{\string
      \newlabel{#1}{{\@currentlabel}{\thepage}}}}}\@gtempa
   \if@nobreak \ifvmode\nobreak\fi\fi\fi\@esphack}
        \gdef\@eqnlabel{#1}}
\def\@eqnlabel{}
\def\@vacuum{}
\def\draftmarginnote#1{\marginpar{\raggedright\scriptsize\tt#1}}

\def\draft{\oddsidemargin -.5truein
        \def\@oddfoot{\sl preliminary draft \hfil
        \rm\thepage\hfil\sl\today\quad\militarytime}
        \let\@evenfoot\@oddfoot \overfullrule 3pt
        \let\label=\draftlabel
        \let\marginnote=\draftmarginnote
   \def\@eqnnum{(\theequation)\rlap{\kern\marginparsep\tt\@eqnlabel}%
\global\let\@eqnlabel\@vacuum}  }

\def\draft2{
        \def\@oddfoot{\sl preliminary draft \hfil
        \rm\thepage\hfil\sl\today\quad\militarytime}
        \let\@evenfoot\@oddfoot \overfullrule 3pt
        \let\label=\draftlabel
        \let\marginnote=\draftmarginnote
   \def\@eqnnum{(\theequation)\rlap{\kern\marginparsep\tt\@eqnlabel}%
\global\let\@eqnlabel\@vacuum}  }

\def\preprint{\twocolumn\sloppy\flushbottom\parindent 2em
        \leftmargini 2em\leftmarginv .5em\leftmarginvi .5em
        \oddsidemargin -.5in    \evensidemargin -.5in
        \columnsep .4in \footheight 0pt
        \textwidth 10.in        \topmargin  -.4in
        \headheight 12pt \topskip .4in
        \textheight 6.9in \footskip 0pt
        \def\@oddhead{\thepage\hfil\addtocounter{page}{1}\thepage}
        \let\@evenhead\@oddhead \def\@oddfoot{} \def\@evenfoot{} }

\def\numberbysection{\@addtoreset{equation}{section}
        \def\theequation{\thesection.\arabic{equation}}}

\def\underline#1{\relax\ifmmode\@@underline#1\else
        $\@@underline{\hbox{#1}}$\relax\fi}

\def\titlepage{\@restonecolfalse\if@twocolumn\@restonecoltrue\onecolumn
     \else \newpage \fi \thispagestyle{empty}\c@page\z@
        \def\thefootnote{\fnsymbol{footnote}} }

\def\endtitlepage{\if@restonecol\twocolumn \else \newpage \fi
        \def\thefootnote{\arabic{footnote}}
        \setcounter{footnote}{0}}  

\catcode`@=12
\relax

\def\figcap{\section*{Figure Captions\markboth
        {FIGURECAPTIONS}{FIGURECAPTIONS}}\list
        {Figure \arabic{enumi}:\hfill}{\settowidth\labelwidth{Figure
999:}
        \leftmargin\labelwidth
        \advance\leftmargin\labelsep\usecounter{enumi}}}
 \relax
\def\tablecap{\section*{Table Captions\markboth
        {TABLECAPTIONS}{TABLECAPTIONS}}\list
        {Table \arabic{enumi}:\hfill}{\settowidth\labelwidth{Table
999:}
        \leftmargin\labelwidth
        \advance\leftmargin\labelsep\usecounter{enumi}}}
 \relax
\def\reflist{\section*{References\markboth
        {REFLIST}{REFLIST}}\list
        {[\arabic{enumi}]\hfill}{\settowidth\labelwidth{[999]}
        \leftmargin\labelwidth
        \advance\leftmargin\labelsep\usecounter{enumi}}}
 \relax
\makeatletter
\newcounter{pubctr}
\def\publist{\@ifnextchar[{\@publist}{\@@publist}}
\def\@publist[#1]{\list
        {[\arabic{pubctr}]\hfill}{\settowidth\labelwidth{[999]}
        \leftmargin\labelwidth
        \advance\leftmargin\labelsep
        \@nmbrlisttrue\def\@listctr{pubctr}
        \setcounter{pubctr}{#1}\addtocounter{pubctr}{-1}}}
\def\@@publist{\list
        {[\arabic{pubctr}]\hfill}{\settowidth\labelwidth{[999]}
        \leftmargin\labelwidth
        \advance\leftmargin\labelsep
        \@nmbrlisttrue\def\@listctr{pubctr}}}
 \relax
\makeatother

\def\be{\begin{equation}}
\def\ee{\end{equation}}
\def\ba{\begin{eqnarray}}
\def\ea{\end{eqnarray}}

\def\Tr{\text{Tr}}
\def\fe{\mathfrak{e}}

\def\bX{\mathbb{X}}
\def\bB{\mathbb{B}}
\def\bU{\mathbb{U}}

\def\r{\rho}
\def\a{\alpha}

\def\b{\beta}

\def\g{\gamma}
\def\G{\Gamma}
\def\d{\delta}

\def\e{\epsilon}

\def\th{\theta}

\def\m{\mu}
\def\n{\nu}
\def\om{\omega}
\def\Om{\Omega}
\def\l{\lambda}

\def\s{\sigma}

\def\cC{{\cal C}}

\def\cF{{\cal F}}

\def\cN{{\cal N}}
\def\cO{{\cal O}}

\def\no{\noindent}

\def\IR{\relax{\rm I\kern-.18em R}}

\def\inv{^{\raise.0ex\hbox{${\scriptscriptstyle -}$}\kern-.05em 1}}

\begin{document}


\renewcommand{\theequation}{\thesection.\arabic{equation}}
\csname @addtoreset\endcsname{equation}{section}

\begin{titlepage}
\begin{center}

\hfill HU-EP-26/42

\phantom{xx}
\vskip 0.5in

{\large \bf Elliptic deformations of the $AdS_3 \times S^3_+ \times S^3_- \times S^1$ geometry}

\vskip 0.5in

{\bf Georgios Itsios}\phantom{x}  

Institut f\"{u}r Physik, Humboldt-Universit\"{a}t zu Berlin,\\
IRIS Geb\"{a}ude, Zum Gro{\ss}en Windkanal 2, 12489 Berlin, Germany\\

\vskip .2in


\end{center}

\vskip .4in

\centerline{\bf Abstract}

\no  We construct elliptic deformations of the near-horizon geometry arising from the D1--D5--D5 intersection, consistent with the type--IIB supergravity equations of motion. The corresponding background is controlled by three positive continuous parameters and an additional flux parameter. Its geometry is supported by a Ramond-Ramond (RR) three-form and a self-dual five-form. The undeformed case, which preserves $16$ supercharges, is recovered when all three parameters are equal. In the elliptic case, where all three parameters are different, supersymmetry is completely broken. However, when any two of the parameters are equal, we were able to identify three supersymmetric branches preserving $8$ supercharges. The construction also admits a non-supersymmetric branch with vanishing RR three-form.

\vfill
\no
 {
gitsios@gmail.com  
}

\end{titlepage}
\vfill
\eject



\def\baselinestretch{1.2}
\baselineskip 20 pt

\newcommand{\eqn}[1]{(\ref{#1})}

\tableofcontents

\section{Introduction}

Supergravity backgrounds that originate from intersecting brane configurations are of particular importance due to their well-defined microscopic origin. In addition, they find a special place in the context of the AdS/CFT correspondence, as their near-horizon limits often lead to geometries containing Anti-de-Sitter spaces, thus connecting gravitational backgrounds to lower-dimensional field theories. In many cases, these configurations preserve part of the original supersymmetry, which may be enhanced near the horizon \cite{Cowdall:1998bu,Boonstra:1998yu}. Holographically, the presence of supersymmetry might impose important constraints on both the gravity and field theory sides. A particularly interesting example is that of the NS1--NS5--NS5 intersection, or its S-dual D1--D5--D5 intersection, both with the geometry $AdS_3 \times S^3_+ \times S^3_- \times S^1$ near the horizon. This background preserves $16$ supercharges and has attracted attention as a paradigm for studying the $AdS_3/CFT_2$ correspondence. The holographic dual involves a two-dimensional field theory with large $\cN = (4,4)$ superconformal symmetry \cite{Tong:2014yna}.

Deforming such backgrounds in a controlled way through a number of continuous parameters often leads to new families of supergravity solutions which retain some of their original properties. These offer possibilities for studying the change of the corresponding geometries and fluxes, the breaking or enhancement of supersymmetry and the breaking or emergence of symmetries. In many cases, the Neveu--Schwarz (NS) sector of these solutions defines a classically integrable bosonic string $\sigma$-model. Integrability is a powerful property for the study of string dynamics using methods that would otherwise be difficult to apply, and its preservation under deformations is particularly valuable, especially in the context of holography. Indeed, the undeformed string $\sigma$-model on $AdS_3 \times S^3_+ \times S^3_- \times S^1$ is known to be classically integrable even in the presence of a Ramond--Ramond flux \cite{Babichenko:2009dk}.

Several classes of integrability-preserving deformations of non-linear $\sigma$-models have been developed and extensively studied. These include the $\eta$-deformations, which are based on solutions of the classical Yang--Baxter equation \cite{Klimcik:2002zj,Delduc:2013qra}, and the $\lambda$-deformations, which are constructed from principal chiral models (PCMs) and Wess--Zumino--Witten (WZW) models \cite{Sfetsos:2013wia}. In particular, $\lambda$-deformations of the near-horizon geometries associated with the NS1--NS5 and NS1--NS5--NS5 brane intersections found a place in type--II supergravity. These gave rise to families of supersymmetric backgrounds preserving $8$ supercharges \cite{Itsios:2023kma,Itsios:2023uae}. Other integrable and supersymmetric deformations of $AdS_3 \times S^3_+ \times S^3_- \times S^1$ have also been constructed using TsT transformations \cite{Seibold:2025fnu}. More recently, attention has turned to elliptic deformations of the principal chiral model, originally studied by Cherednik \cite{Cherednik:1981df}, which generalise the familiar trigonometric deformations while preserving classical integrability \cite{Lacroix:2023qlz}. The corresponding geometries have been studied in the context of $AdS_3 \times S^3 \times T^4$, where embeddings into type--II supergravity have been constructed and the supersymmetry and integrability properties of the resulting string backgrounds have been investigated \cite{Hoare:2023zti,Hoare:2025rtl}.

Motivated by these developments, in this work we investigate elliptic deformations of the PCM on $SL(2,\mathbb{R}) \times SU(2)_+ \times SU(2)_-$ and construct a corresponding family of solutions of type--IIB supergravity. The ten-dimensional backgrounds are supported by RR three-form and self-dual five-form fluxes, with vanishing NS--NS two-form and constant dilaton. The solutions depend on continuous deformation and flux parameters, subject to constraints imposed by the supergravity equations of motion and the reality of the fields. We investigate their supersymmetry properties by analysing the dilatino and gravitino equations, together with the corresponding integrability conditions of the latter. We find that generic elliptic deformations break supersymmetry completely. Nevertheless, three special branches corresponding to trigonometric degenerations preserve $8$ supercharges, while the undeformed background preserves $16$. Our results thus provide a family of type--IIB backgrounds in which the geometry and RR fluxes can be continuously deformed, allowing us to identify precisely the conditions under which supersymmetry survives
\footnote{
After the submission of the first version of this manuscript,
we became aware of the earlier work \cite{Noris:2026pvq},
in which supersymmetric warped deformations of the
$AdS_3 \times S^3 \times S^3 \times \mathbb{R}^2$
background of eleven-dimensional supergravity were constructed.
It would be interesting to investigate the precise relation
between a subset of these solutions and the supersymmetric
trigonometric backgrounds constructed in the present work,
possibly through T- and S-dualities after dimensional reduction.

We also became aware of the recent work \cite{Meur:2026icf},
which appeared after the submission of the first version
of this manuscript. The authors independently construct
elliptically deformed type--IIB backgrounds and analyse their
supersymmetry properties, obtaining results in agreement
with ours. Their work additionally investigates the pp-wave
limit of the elliptic background and its relation to
Yang--Baxter deformations in the trigonometric limit.
}.
While the underlying bosonic models are classically integrable, determining whether integrability extends to the complete Green--Schwarz superstring remains a separate question.

The rest of the paper is organised as follows. In Sec. \ref{sec:Preliminaries}, we introduce the elliptic deformation of the PCM on $SL(2,\mathbb{R}) \times SU(2)_+ \times SU(2)_-$ and discuss its geometric properties. In Sec. \ref{sec:ConstructionOfTypeIIBSolution}, we move to the construction of the type--IIB background associated with the elliptic deformation of $AdS_3 \times S^3_+ \times S^3_- \times S^1$. In Sec. \ref{sec:SupersymmetryAnalysis}, we elaborate on the amount of supersymmetry preserved by the type--IIB background. Conclusions and future directions are presented in Sec. \ref{sec:Conclusions}. The remainder of the paper is supported by a series of appendices. In Appendix \ref{sec:UndeformedSolution}, we review the type--IIB background that originates from the near-horizon limit of the D1--D5--D5 intersection. In Appendix \ref{sec:SUSYconventions}, we include the conventions for the dilatino and gravitino variations in type--IIB supergravity. In Appendix \ref{sec:integrabilityOfGravitino}, we present the details of the integrability conditions for the gravitino equations, and finally, in Appendix \ref{sec:SupersymmetricBranches}, we construct the Killing spinors for the supersymmetric branches of the type--IIB background.

\section{Preliminaries}
\label{sec:Preliminaries}

We begin with a review of the elliptic deformations associated with the principal chiral model on $G = SL(2,\mathbb{R}) \times SU(2)_+ \times SU(2)_-$, where the $\pm$ subscripts simply distinguish the two $SU(2)$s. The action of the undeformed model can describe strings propagating on $AdS_3 \times S^3_+ \times S^3_-$ and it takes the simple form
\footnote{
We adopt the following convention for the worldsheet coordinates
\[
d^2\xi := d\tau d\s \, , \qquad 
\s^\pm := \tau \pm \s \, , \qquad
\partial_\pm = \frac{1}{2} \left( \partial_\tau \pm \partial_\s \right) \, .
\]
}
\begin{equation}
 \label{PCMaction}
 S = - \frac{\kappa^2}{\pi} \int d^2\xi \, \Tr\left( g^{-1} \partial_+g g^{-1} \partial_-g \right) \, ,
\end{equation}
where for the group element we choose the following parametrisation
\begin{equation}
 g = e^{T J^2} \, e^{U J^3} \, e^{V J^1} \, e^{\Phi_+ J^2_+} \, e^{X_+ J^3_+} \, e^{Y_+ J^1_+} \, e^{\Phi_- J^2_-} \, e^{X_- J^3_-} \, e^{Y_- J^1_-} \, .
\end{equation}
In the above notation the coordinates $(T,U,V)$ parametrise the $AdS_3$, while $(\Phi_\pm, X_\pm, Y_\pm)$ are the coordinates on the two three-spheres. The generators $J^a$ and $J^a_\pm$ with $a = 1,2,3$ are defined in terms of the Pauli matrices as follows
\begin{equation}
 \label{GeneratorsJ}
 \begin{aligned}
  & J^1 =
  \begin{pmatrix}
   \s_1 & 0 & 0
   \\
   0     & 0 & 0
   \\
   0     & 0 & 0
  \end{pmatrix}
  \, , \qquad
  J^2 =
  \begin{pmatrix}
   i \s_2 & 0 & 0
   \\
   0       & 0 & 0
   \\
   0       & 0 & 0
  \end{pmatrix}
  \, , \qquad
  J^3 =
  \begin{pmatrix}
   \s_3 & 0 & 0
   \\
   0     & 0 & 0
   \\
   0     & 0 & 0
  \end{pmatrix}
  \, ,
  \\[5pt]
  & J^a_+ =
  \begin{pmatrix}
   0  & 0 & 0
   \\
   0  & i \s_a & 0
   \\
   0  & 0 & 0
  \end{pmatrix}
  \, , \,\,\,\,\quad
  J^a_- =
  \begin{pmatrix}
   0  & 0 & 0
   \\
   0  & 0 & 0
   \\
   0 & 0 & i \s_a
  \end{pmatrix}
  \, , \qquad
  a = 1,2,3 \, .
 \end{aligned}
\end{equation}
The undeformed target space can be conveniently expressed in terms of an orthonormal frame defined as
\begin{equation}
 \label{UndeformedFrame}
 \begin{aligned}
  & \fe^0 = \frac{1}{2} \Tr \left( g^{-1} dg J^2\right) \, , \,\qquad
     \fe^1 = \frac{1}{2} \Tr \left( g^{-1} dg J^1\right) \, , \,\qquad
     \fe^2 = \frac{1}{2} \Tr \left( g^{-1} dg J^3\right) \, ,
     \\[5pt]
   & \fe^3 = \frac{1}{2} \Tr \left( g^{-1} dg J^2_+\right) \, , \qquad
      \fe^4 = \frac{1}{2} \Tr \left( g^{-1} dg J^1_+\right) \, , \qquad
      \fe^5 = \frac{1}{2} \Tr \left( g^{-1} dg J^3_+\right) \, ,
      \\[5pt]
   & \fe^6 = \frac{1}{2} \Tr \left( g^{-1} dg J^2_-\right) \, , \qquad
       \fe^7 = \frac{1}{2} \Tr \left( g^{-1} dg J^1_-\right) \, , \qquad
       \fe^8 = \frac{1}{2} \Tr \left( g^{-1} dg J^3_-\right) \, .
 \end{aligned}
\end{equation}
The explicit parametrisation of the frame components in terms of the coordinates $(T,U,V,\Phi_\pm, X_\pm, Y_\pm)$ is given in Appendix \ref{sec:UndeformedSolution}. Correspondingly, the above frame satisfies the following useful properties
\begin{equation}
 \label{dfrake}
 \begin{aligned}
  & d\fe^0 = - 2 \, \fe^1 \wedge \fe^2 \, , \qquad
     d\fe^1 = - 2 \, \fe^0 \wedge \fe^2 \, , \qquad
     d\fe^2 = 2 \, \fe^0 \wedge \fe^1 \, ,
  \\[5pt]
  & d\fe^3 = 2 \, \fe^4 \wedge \fe^5 \, , \;\;\,\,\qquad
     d\fe^4 = - 2 \, \fe^3 \wedge \fe^5 \, , \,\qquad
     d\fe^5 = 2 \, \fe^3 \wedge \fe^4 \, ,
  \\[5pt]
  & d\fe^6 = 2 \, \fe^7 \wedge \fe^8 \, , \;\;\,\,\qquad
     d\fe^7 = - 2 \, \fe^6 \wedge \fe^8 \, , \,\qquad
     d\fe^8 = 2 \, \fe^6 \wedge \fe^7 \, .
 \end{aligned}
\end{equation}
Furthermore, in this basis the Ricci tensor is normalised such that
\begin{equation}
 R_{ab} = - 2 \, \eta_{ab} \qquad (a,b = 0,1,2) \, ,
 \qquad
 R_{ab} = 2 \, \d_{ab} \qquad (a,b = 3, \ldots , 8) \, .
\end{equation}
Hence, each of the three subspaces is an Einstein space of unit radius. On the other hand, the Ricci curvature of the nine-dimensional space is $R = 6$.

\no \textbf{Comment}

Due to the non-vanishing curvature, in the absence of dilaton and Kalb-Ramond field, the above geometry does not admit an embedding into type--II supergravity. A way out would be to introduce different radii for the three-dimensional subspaces which must be suitably related (see the discussion around eq. \eqref{radiiCond}). This can be achieved by rescaling the frame \eqref{UndeformedFrame}. The full type--IIB solution on $AdS_3 \times S^3_+ \times S^3_- \times S^1$ is given in Appendix \ref{sec:UndeformedSolution}.

Elliptic deformations of the PCM are constructed in terms of an operator $\cO$, which enters the PCM action \eqref{PCMaction} in the following fashion
\begin{equation}
 \label{DeformedModel}
 S = - \frac{\kappa^2}{\pi} \int d^2\xi \,
 \Tr\left( g^{-1} \partial_+g \,
 \cO\left(g^{-1} \partial_-g\right) \right) \, .
\end{equation}
The deforming operator $\cO$ here acts linearly on the
elements of the Lie algebra $\mathfrak{g}$ of the group $G$.
In particular, $\cO: \mathfrak{g} \to \mathfrak{g}$ with
\begin{equation}
 \cO \big( J^k \big) = - \a_k \, J^k \, , \qquad
 \cO \big( J^k_+ \big) = \b_k \, J^k_+ \, , \qquad
 \cO \big( J^k_- \big) = \g_k \, J^k_- \, , \qquad
 k = 1,2,3 \, ,
\end{equation}
where no summation is assumed on the right hand sides
above. Hence, the generators are eigenvectors of $\cO$,
with eigenvalues $-\a_k$, $\b_k$ and $\g_k$, respectively.
The above sign convention for the operator $\cO$ ensures
the correct signature of the target space. In the case
at hand, the model \eqref{DeformedModel} is classically
integrable on each of the $SL(2,\mathbb{R})$ and
$SU(2)_\pm$ factors
\cite{Cherednik:1981df,Lacroix:2023qlz,Hoare:2023zti}.

The effect of the operator $\cO$ in the geometry is a rescaling of the frame components \eqref{UndeformedFrame} by the positive deformation parameters $\a_k , \, \b_k , \, \g_k \; (k = 1,2,3)$. More precisely, the new frame reads
\begin{equation}
 \label{DeformedFrame}
 \begin{aligned}
  & e^0 = \sqrt{\a_2} \, \fe^0 \, , \,\qquad
     e^1 = \sqrt{\a_1} \, \fe^1 \, , \,\qquad
     e^2 = \sqrt{\a_3} \, \fe^2 \, ,
  \\[5pt]
  & e^3 = \sqrt{\b_2} \, \fe^3 \, , \qquad
     e^4 = \sqrt{\b_1} \, \fe^4 \, , \qquad
     e^5 = \sqrt{\b_3} \, \fe^5 \, ,
  \\[5pt]
  & e^6 = \sqrt{\g_2} \, \fe^6 \, , \,\qquad
     e^7 = \sqrt{\g_1} \, \fe^7 \, , \,\qquad
     e^8 = \sqrt{\g_3} \, \fe^8 \, .
 \end{aligned}
\end{equation}
The analogue of \eqref{dfrake} is
\begin{equation}
 \label{de}
 \begin{aligned}
  & de^0 = - 2 \, A_2 \, e^1 \wedge e^2 \, , \qquad
     de^1 = - 2 \, A_1 \, e^0 \wedge e^2 \, , \qquad
     de^2 = 2 \, A_3 \, e^0 \wedge e^1 \, ,
  \\[5pt]
  & de^3 = 2 \, B_2 \, e^4 \wedge e^5 \, , \;\;\,\,\qquad
     de^4 = - 2 \, B_1 \, e^3 \wedge e^5 \, , \,\qquad
     de^5 = 2 \, B_3 \, e^3 \wedge e^4 \, ,
  \\[5pt]
  & de^6 = 2 \, C_2 \, e^7 \wedge e^8 \, , \;\;\,\,\qquad
     de^7 = - 2 \, C_1 \, e^6 \wedge e^8 \, , \,\qquad
     de^8 = 2 \, C_3 \, e^6 \wedge e^7 \, ,
 \end{aligned}
\end{equation}
where for convenience we defined the constants
\begin{equation}
 \label{ABG}
 A_i = \frac{\a_i}{\sqrt{\a_1 \, \a_2 \, \a_3}} \, , \qquad
 B_i = \frac{\b_i}{\sqrt{\b_1 \, \b_2 \, \b_3}} \, , \qquad
 C_i = \frac{\g_i}{\sqrt{\g_1 \, \g_2 \, \g_3}} \, , \quad
 (i = 1,2,3) \, .
\end{equation}
The non-vanishing components of the Ricci tensor are
\begin{equation}
 \begin{aligned}
  & R_{00} = \frac{4}{\a_2} - 2 \left(  A^2_1 - A^2_2 + A^2_3 \right) \, , \;\;\;\qquad
     R_{11} = -\frac{4}{\a_1} - 2 \left(  A^2_1 - A^2_2 - A^2_3 \right) \, ,
  \\[5pt]
  & R_{22} = -\frac{4}{\a_3} + 2 \left(  A^2_1 + A^2_2 - A^2_3 \right) \, , \qquad
     R_{33} = \frac{4}{\b_2} - 2 \left(  B^2_1 - B^2_2 + B^2_3 \right) \, ,
  \\[5pt]
  & R_{44} = \frac{4}{\b_1} + 2 \left(  B^2_1 - B^2_2 - B^2_3 \right) \, , \;\;\;\,\,\qquad
     R_{55} = \frac{4}{\b_3} - 2 \left(  B^2_1 + B^2_2 - B^2_3 \right) \, ,
 \end{aligned}
\end{equation}
and the $(R_{66}, \, R_{77}, \, R_{88})$ can be obtained from $(R_{33}, \, R_{44}, \, R_{55})$ after mapping $\b_i \mapsto \g_i$ and $B_i \mapsto C_i$. The Ricci curvature then reads
\begin{equation}
 R = \sum\limits_{i = 1}^3 \left( 2 \, \left( A^2_i - B^2_i - C^2_i \right) - \frac{4}{\a_i} + \frac{4}{\b_i} + \frac{4}{\g_i} \right) \, .
\end{equation}
Moreover, the undeformed limit is obtained after setting $\a_k = \b_k = \g_k = L^2 \ne 0 \; (k = 1,2,3)$. In this case $R = \nicefrac{6}{L^2}$. Therefore in the absence of a dilaton and a Kalb-Ramond field the above geometry fails to satisfy the dilaton equation of the type--II supergravities. As we will see later, we can circumvent this by introducing a radius for each three-dimensional subspace.

The undeformed model is invariant under the global left and right action of the group, i.e. under $G_{L} \times G_{R}$. 
However, for a generic deformation where $\a_i \ne \a_j$, $\b_i \ne \b_j$ and $\g_i \ne \g_j$ with $i \ne j$, only the left action remains a symmetry. This is realised in terms of the Killing vectors
\begin{equation}
 \begin{aligned}
   & \begin{gathered}
    k_1 = \frac{\cos(2 T)}{\cosh(2 U)} \, \partial_V - \sin(2 T) \, \partial_U - \tanh(2 U) \cos(2 T) \, \partial_T \, ,
    \\[5pt]
    k_2 = \partial_T \, , \qquad
    k_3 = \frac{\sin(2 T)}{\cosh(2 U)} \, \partial_V + \cos(2 T) \, \partial_U - \tanh(2 U) \sin(2 T) \, \partial_T \, ,
   \end{gathered}
   \\[5pt]
   & \begin{gathered}
    k_4 = \frac{\cos(2 \Phi_+)}{\cos(2 X_+)} \, \partial_{Y_+} - \sin(2 \Phi_+) \, \partial_{X_+} + \tan(2 X_+) \cos(2 \Phi_+) \, \partial_{\Phi_+} \, ,
    \\[5pt]
    k_5 = \partial_{\Phi_+} \, , \qquad
    k_6 = \frac{\sin(2 \Phi_+)}{\cos(2 X_+)} \, \partial_{Y_+} + \cos(2 \Phi_+) \, \partial_{X_+} + \tan(2 X_+) \sin(2 \Phi_+) \, \partial_{\Phi_+} \, .
   \end{gathered}
 \end{aligned}
\end{equation}
Three more killing vectors are obtained from the last three above after mapping the coordinates $(X_+ , \, Y_+ , \, \Phi_+)$ to $(X_- , \, Y_- , \, \Phi_-)$ respectively. These vectors close under the algebra
\begin{equation}
 \left[ k_a , \, k_b \right] = - f_{ab}{}^c \, k_c \, ,
\end{equation}
where $f_{ab}{}^c$ are the structure constants that correspond to the generators \eqref{GeneratorsJ}.

When any two parameters among the $\a_i$ $(i = 1,2,3)$ are equal, the isometry group is enhanced by one Killing vector associated with a one-dimensional subgroup of the global right action of $SL(2,\mathbb{R})$. This subgroup is $U(1)$ when $\a_1 = \a_3$, and non-compact when $\a_1 = \a_2$ or $\a_2 = \a_3$. Similarly, when any two parameters among the $\b_i$ or $\g_i$ are equal, an additional right-acting $U(1)$ isometry appears.

\section{Constructing the type--IIB solution}
\label{sec:ConstructionOfTypeIIBSolution}

In this section we dive into the construction of the type--IIB background that represents an elliptic deformation of the $AdS_3 \times S^3_+ \times S^3_- \times S^1$ geometry. For simplicity, we will restrict to the case where the deformation parameters $\b_i , \, \g_i \;\; (i = 1,2,3)$ for the three-spheres are related to those for $AdS_3$ as
\begin{equation}
 \label{Rescalings}
 \b_i = \frac{\a_i}{p^2} \, , \qquad
 \g_i = \frac{\a_i}{q^2} \qquad \Rightarrow \qquad
 B_i = p \, A_i \, , \qquad
 C_i = q \, A_i\, , \qquad
 (i = 1,2,3) \, .
\end{equation}
For the moment $p$ and $q$ are positive constant parameters, while the $A_i$, $B_i$ and $C_i$ are defined as in eq. \eqref{ABG}. The parameters $p$ and $q$ correspond to the radii of the three-spheres relative to the $AdS_3$ radius
\footnote{
 In particular $p = \nicefrac{L}{L_+}$ and $q = \nicefrac{L}{L_-}$ with $p^2 + q^2 = 1$, where $L$ is the radius associated with $AdS_3$ and $L_\pm$ the ones associated with $S^3_{\pm}$. See the relevant discussion in Appendix \ref{sec:UndeformedSolution}.
}.
Distinct choices for $\a_1 , \, \a_2$ and $\a_3$ lead to different types of deformations. For example, the case where $\a_1 = \a_2 \ne \a_3$ is associated with the so-called trigonometric deformation of the PCMs on $SL(2, \mathbb{R})$ and $SU(2)$, while that where $\a_i \ne \a_j$ for all $i \ne j$ to the elliptic deformation.

Starting with the metric, we will express it in terms of the frame \eqref{DeformedFrame} and make use of \eqref{UndeformedFrame} and \eqref{Rescalings}. The corresponding line element is simply
\begin{equation}
 \label{DeformedGeometry}
 ds^2 = - (e^0)^2 + (e^1)^2 + \ldots + (e^8)^2 + d\om^2 \, ,
\end{equation}
where $\om$ is the coordinate on the circle $S^1$. The curvature of this space now becomes
\begin{equation}
 \label{CurvatureDef}
 R = \left( 1 - p^2 - q^2 \right) \sum\limits_{i = 1}^3 \left( 2 A^2_i - \frac{4}{\a_i} \right) \, ,
\end{equation}
which vanishes when the condition \eqref{radiiCond} holds. In the absence of deformation $\a_1 = \a_2 = \a_3 = L^2$ and therefore $R = - \nicefrac{6 (1 - p^2 - q^2)}{L^2}$. Since our construction must reduce to the undeformed case presented in Appendix \ref{sec:UndeformedSolution}, we expect that the condition \eqref{radiiCond} is valid for generic values of $\a_i \, (i = 1,2,3)$. For the rest of the NS fields, i.e. the dilaton and Kalb-Ramond field, we will assume that $\Phi = B = 0$.

For the RR sector we will adopt an ansatz for the three-form, which is inspired from the three-form in the undeformed case \eqref{F3Undeformed}. More precisely, we take
\begin{equation}
 \label{DeformedF3}
 F_3 = 2 \m \left( e^{012} + p \, e^{345} + q \, e^{678} \right) \, ,
\end{equation}
where the multiplicative factor is a constant, as it is dictated by the Bianchi and Maxwell equations $d F_3 = d \star F_3 = 0$. Its value will be determined by the rest of the equations of motion. In the expression above and in what follows we make use of the abbreviated notation $e^{a_1 \ldots a_k} = e^{a_1} \wedge \ldots \wedge e^{a_k}$.

We will also consider the existence of a self-dual RR five-form. For this, it is useful to introduce the following self-dual forms
\begin{equation}
 \begin{aligned}
  & \Om_1 = \big( 1 + \star \big) \left( q \, e^{02357} + p \, e^{02468} + e^{02479} \right) \, ,
  \\[5pt]
  & \Om_2 = \big( 1 + \star \big) \left( q \, e^{03789} - p \, e^{04569} + e^{04578} \right) \, ,
  \\[5pt]
  & \Om_3 = \big( 1 + \star \big) \left( q \, e^{01348} + p \, e^{01567} - e^{01589} \right) \, ,
 \end{aligned}
\end{equation}
where we introduce $e^9 = d\om$. These forms, as well as their Hodge duals, are closed provided that the condition \eqref{radiiCond} holds. Indeed, acting with the exterior derivative we find
\begin{equation}
 \begin{aligned}
  & d\Om_1 = d\star\Om_1 = 2 A_1 \left( 1 - p^2 - q^2 \right) \, e^{023568} \, ,
  \\[5pt]
  & d\Om_2 = d\star\Om_2 = - 2 A_2 \left( 1 - p^2 - q^2 \right) \, e^{124578} \, ,
  \\[5pt]
  & d\Om_3 = d\star\Om_3 = - 2 A_3 \left( 1 - p^2 - q^2 \right) \, e^{013467} \, .
 \end{aligned}
\end{equation}
Then, for the RR five-form we assume the ansatz
\begin{equation}
 \label{DeformedF5}
 F_5 = 2 \left( c_1 \, \Om_1 + c_2 \, \Om_2 + c_3 \, \Om_3 \right) \, ,
\end{equation}
where $c_i \, (i = 1,2,3)$ are constants, as it is suggested by the Bianchi equation $d F_5 = 0$. Their values will be fixed by the Einstein equations.

Moving to the type--IIB equations of motion, we can easily see that we are left only with the dilaton and Einstein equations, as the rest are trivially satisfied by the ansatz. Starting with the dilaton equation, this reduces to the zero curvature condition, $R = 0$. In this case the curvature is given by eq. \eqref{CurvatureDef} indicating that the dilaton equation is satisfied if we impose the condition \eqref{radiiCond}. On the other hand, the Einstein equations in this case read
\begin{equation}
 R_{ab} = \frac{1}{4} (F^2_3)_{ab} + \frac{1}{96} (F^2_5)_{ab} - \frac{1}{24} \eta_{ab} F^2_3 \, ,
\end{equation}
where all indices are flat. This provides an algebraic system for the constant parameters $c_i \, (i = 1,2,3)$ and $\m$ which can be solved by
\footnote{
The Einstein equations determine the squares of the parameters $c_i$ $(i=1,2,3)$, while their signs can be chosen independently. Here we choose the non-negative roots.
}
\begin{equation}
 \label{solParams}
 \begin{gathered}
  c_1 = \sqrt{\frac{- \a_1 + \a_2 + \a_3}{\a_2 \, \a_3} - \m^2} \, , \qquad
  c_2 = \sqrt{\frac{- \a_1 + \a_2 - \a_3}{\a_1 \, \a_3} + \m^2} \, ,
  \\[5pt]
  c_3 = \sqrt{\frac{\a_1 + \a_2 - \a_3}{\a_1 \, \a_2} - \m^2} \, .
 \end{gathered}
\end{equation}
Hence we find that $\m$ can be chosen freely provided that the parameters $c_i \, (i = 1,2,3)$ are real. Reality restricts the values of $\m$ which is bounded as
\begin{equation}
 \label{Rangemu}
 \text{max}\left( 0, \frac{\a_1 - \a_2 + \a_3}{\a_1 \a_3} \right) \leq \m^2 \leq \text{min}\left( \frac{ - \a_1 + \a_2 + \a_3}{\a_2 \a_3}, \frac{\a_1 + \a_2 - \a_3}{\a_1 \a_2} \right) \, .
\end{equation}
Moreover, by inspecting the combinations $c^2_1 + c^2_2$ and $c^2_2 + c^2_3$ we find
\begin{equation}
 \a_2 \geq \text{max} \left( \a_1 , \a_3 \right) \, .
\end{equation}
On the other hand, when $\m = 0$ reality implies the stronger bound
\begin{equation}
 \a_2 \geq \a_1 + \a_3 \, .
\end{equation}
It is also evident that the choice $\m = 0$ does not support the undeformed case where all deformation parameters are equal. Below we make contact with some solutions that are already known in the literature.

\no \textbf{The undeformed case.} Setting $\a_1 = \a_2 = \a_3 = L^2$ should reduce to the known type--IIB background on $AdS_3 \times S^3_+ \times S^3_- \times S^1$, which is reviewed in Appendix \ref{sec:UndeformedSolution}. Indeed in this case the double inequality \eqref{Rangemu} fixes $\m^2 = L^{-2}$ and $c_1 = c_2 = c_3 = 0$. Therefore the self-dual RR five-form is trivial.

\no \textbf{The decompactified limit.} Another possibility would be to consider the limit where one of the three-sphere radii becomes infinite. For such a limit to make sense one has to rescale the sphere coordinates appropriately. For example, making the radius of the second sphere infinite amounts to sending $q \to 0$. At the same time we need to consider the rescaling
\begin{equation}
 (X_- , \, Y_- , \, \Phi_-) \mapsto q \left( \frac{u_1}{\sqrt{\a_3}} , \, \frac{u_2}{\sqrt{\a_1}} , \, \frac{u_3}{\sqrt{\a_2}} \right) \, , \qquad
 q \to 0 \, .
\end{equation}
As a result, the second three-sphere decompactifies into a flat space. In this limit, the metric and RR fluxes reduce locally to a particular member of the family of elliptically deformed $AdS_3 \times S^3 \times T^4$ supergravity solutions constructed in \cite{Hoare:2023zti}. The four flat directions are parametrised by $(u_1,u_2,u_3,\om)$.

\no \textbf{Comment}

The type--IIB supergravity realisation of the PCM on $SL(2,\mathbb{R}) \times SU(2)_+ \times SU(2)_-$ can also arise from the near-horizon limit of the D1-D5-D5 brane intersection. Therefore, the background discussed above consisting of the geometry \eqref{DeformedGeometry} and the RR fields \eqref{DeformedF3} and \eqref{DeformedF5}, can be viewed as a deformation of the aforementioned brane setup. An S-duality transformation in this case exchanges the NS and RR three-forms keeping the other fields intact. The corresponding solution can be seen as a deformation of the near-horizon limit for the NS1--NS5--NS5 brane intersection \cite{Cowdall:1998bu}.

It is worth noticing that the deformation generates a self-dual RR five-form, which is associated with the RR four-form potential coupling to D3-branes. It would be interesting to investigate whether the deformed background can arise as the near-horizon limit of a more generic intersecting-brane configuration that degenerates to the D1--D5--D5 system in the absence of deformation. However, this analysis is beyond the scope of this paper.

\section{Supersymmetry analysis}
\label{sec:SupersymmetryAnalysis}

We now move to the computation of the supersymmetry amount preserved by the background constructed in the previous section. To this end, one needs to examine the vanishing of the dilatino and gravitino variations \eqref{DilatinoEq}, \eqref{GravitinoEq}.

Before we enter into the details, we note that the expressions for $\slashed{F}_3$ and $\slashed{F}_5$ simplify to
\begin{equation}
 \label{SlashedRR}
 \begin{aligned}
  & \frac{1}{6} \slashed{F}_3 = 2 \, \m \, \G^{012} \, \left( \mathbb{1} + \mathbb{P} \right) \, , \qquad\qquad\qquad
  \mathbb{P} := p \, \G^{012345} + q \, \G^{012678} \, ,
  \\[5pt]
  & \frac{1}{5!} \slashed{F}_5 = 2 \left( c_1 \, \G^{1479} - c_2 \, \G^{0369} + c_3 \, \G^{2589} \right) \, \G^{012} \, \left( \mathbb{1} + \mathbb{P} \right) \, \left( \mathbb{1} + \G^{0 \ldots 9} \right) \, .
 \end{aligned}
\end{equation}
Notice that $\mathbb{P}^2 = (p^2 + q^2) \mathbb{1} = \mathbb{1}$, and therefore $\mathbb{P}$ can be used to build projection conditions. 

Let us begin with the dilatino equation \eqref{DilatinoEq}, where only the RR three-form contributes, when $\m \ne 0$. In this case
\begin{equation}
 \label{ProjectionCondition}
 \d\l = 0 \quad\Rightarrow\quad 
 \slashed{F}_3 \, \epsilon = 0 \quad\Rightarrow\quad
 \mathbb{P} \epsilon = - \epsilon \qquad (\m \ne 0) \, .
\end{equation}
This is the usual projection condition suggesting that the undeformed background preserves $16$ supercharges. In the deformed case one has to check whether the solution of the gravitino equation requires further projections. When $\m = 0$ the above projection does not need to be imposed. Therefore the $\m = 0$ case should be treated separately from the $\m \ne 0$ one.

Moving to the gravitino variation \eqref{GravitinoEq}, after imposing the chirality condition \eqref{ChiralityCondition} and making use of the simplified expressions \eqref{SlashedRR}, we find
\begin{equation}
 \label{GravitinoSimplified}
  \d\psi_a = D_a \epsilon 
  - \frac{1}{4} \Big( \bX_0 + \bX_1 + \bX_2 + \bX_3 \Big) \, \G^{012} \, \left( \mathbb{1} + \mathbb{P} \right) \G_a \, \epsilon \, .
\end{equation}
For later convenience we define the anticommuting matrices $\bX_i \,\, (i = 0, \ldots , 3)$
\begin{equation}
 \begin{aligned}
  & \bX_0 := \m \, \s_1 \, \mathbb{1} \, , \;\qquad\qquad\qquad
  \bX_1 := c_1 \, \left( i \s_2 \right) \, \G^{1479} \, ,
  \\[5pt]
  & \bX_2 := - c_2 \, \left( i \s_2 \right) \, \G^{0369} \, , \quad\quad
  \bX_3 := c_3 \, \left( i \s_2 \right) \, \G^{2589} \, .
 \end{aligned}
\end{equation}
In the above expression, we used the orthogonal frame in order to convert the free spacetime index to a flat one. 

\subsubsection*{The $\m \ne 0$ case}

It is convenient to consider the gravitino components on each subspace of the deformed geometry $\left( AdS_3 \times S^3_+ \times S^3_- \right)_{\text{def}} \times S^1$ separately. When $\m \ne 0$ we can impose the projection \eqref{ProjectionCondition} to find
\begin{equation}
 \label{GravitinoAfterProjection}
 \begin{aligned}
  & \d\psi_a = D_a \epsilon 
  - \frac{1}{2} \Big( \bX_0 + \bX_1 + \bX_2 + \bX_3 \Big) \, \G^{012} \, \G_a \, \epsilon \, , \;\qquad
  (a = 0,1,2)
  \\[5pt]
  & \d\psi_a = D_a \epsilon 
  - \frac{p}{2} \Big( \bX_0 + \bX_1 + \bX_2 + \bX_3 \Big) \, \G^{345} \, \G_a \, \epsilon \, , \,\qquad
  (a = 3,4,5)
  \\[5pt]
  & \d\psi_a = D_a \epsilon 
  - \frac{q}{2} \Big( \bX_0 + \bX_1 + \bX_2 + \bX_3 \Big) \, \G^{678} \, \G_a \, \epsilon \, , \,\qquad
  (a = 6,7,8)
  \\[5pt]
  & \d\psi_9 = D_9 \epsilon = \partial_{\om} \epsilon \, .
 \end{aligned}
\end{equation}
The vanishing of the last component suggests that the Killing spinor $\epsilon$ does not depend on the $S^1$ coordinate $\om$.

Before trying to solve the gravitino equation, it is worth inspecting its integrability. This provides a necessary but not sufficient condition for the existence of a non-zero Killing spinor and therefore of supersymmetry. Writing the gravitino variation as $\d\psi_\m = \partial_\m \e - M_\m \, \e$ --- where $M_\m$ are matrices that contain the spin-connection term, the NS three-form and the RR fields of the supergravity theory --- the integrability condition requires $\left[ \partial_\m , \partial_\n \right] \e = 0$. This amounts to (see also \cite{Hoare:2025rtl} or \cite{Sfetsos:2010uq})
\begin{equation}
 \label{IntegrabilityCondition}
 \cF_{ab} \, \e = \Big( M_c \, \cC^c{}_{ab} - \big[ M_a , M_b \big] \Big) \e = 0 \, , \quad de^a = \frac{1}{2} \cC^a{}_{bc} \, e^b \wedge e^c \, , \quad \cC^a{}_{cb} = - \cC^a{}_{bc} \, .
\end{equation}
Here again Latin indices are flat and we focused on the case where the matrices $M_a$ are constant, like in the present example.

As it is discussed in Appendix \ref{sec:integrabilityOfGravitino}, the above integrability conditions imply that the elliptically deformed background breaks supersymmetry completely. In order to arrive at this conclusion it is enough to focus on the directions where $a, b = 0, 1, 2$. Nevertheless, we are able to identify three branches for the parameters $\a_i$ where the background preserves $8$ supercharges. These are obtained when two of the deformation parameters $\a_i$ are equal to $\m^{-2}$.

\subsubsection*{The $\m = 0$ case}

In the absence of the RR three-form, i.e. when $\m = 0$, the dilatino equation is trivially satisfied and therefore does not impose any constraint on the Killing spinor $\e$. In this case we are left only with the gravitino equations, where their integrability implies that the Killing spinor is trivial, hence no supersymmetry is preserved. To arrive at this conclusion it is sufficient to check the integrability condition for the gravitino equations along the $AdS_3$ directions. The details of the computation are presented in Appendix \ref{sec:integrabilityOfGravitino}.

\subsubsection*{Summary}

Table \ref{SupersymmetrySummary} summarises our findings from the supersymmetry analysis of the background constructed in the previous section. The value of $\m$ is associated with the presence of a RR three-form.
\begin{table}[h!]
\begin{center}
\begin{tabular}{||c c c||} 
 \hline
 \bf{Value of $\m$} & \bf{Relation between $\a_i$} & \bf{Supercharges} \\ [0.5ex] 
 \hline\hline
 $\m \ne 0$ & $\a_1 = \a_2 = \a_3 > 0$ & $16$ \\ 
 \hline
 $\m \ne 0$ & $\a_1 = \a_2 = \nicefrac{1}{\m^2} \, , \quad 0 < \a_3 < \nicefrac{1}{\m^2}$ & $8$ \\
 \hline
  $\m \ne 0$ & $\a_1 = \a_3 = \nicefrac{1}{\m^2} \, , \quad \a_2 > \nicefrac{1}{\m^2}$ & $8$ \\
 \hline
  $\m \ne 0$ & $\a_2 = \a_3 = \nicefrac{1}{\m^2} \, ,\quad 0 < \a_1 < \nicefrac{1}{\m^2}$ & $8$ \\
 \hline
 $\m \ne 0$ & $\a_i \ne \a_j \, , \qquad i \ne j \, , \qquad i,j = 1, 2, 3$ & $0$ \\
 \hline
 $\m = 0$ & $\a_2 \geq \a_1 + \a_3 \, , \qquad  \a_i > 0 \, , \qquad i = 1, 2, 3$ & $0$ \\
 \hline
\end{tabular}
\end{center}
\captionsetup{width=0.8\textwidth}
\caption{Amount of supersymmetry preserved by the type--IIB background for various values of the parameters $\m$ and $\a_i \, (i = 1,2,3)$.}
\label{SupersymmetrySummary}
\end{table}

\section{Conclusions}
\label{sec:Conclusions}

We constructed a family of type-IIB supergravity solutions controlled by three positive continuous deformation parameters $\a_i$ $(i = 1, 2, 3)$ and one flux parameter $\m$. In the generic case where all $\a_i$ are different, the ten-dimensional background represents an elliptic deformation of the geometry that originates from the near-horizon limit of the D1--D5--D5 brane setup and breaks supersymmetry completely. In the special case where $\a_1 = \a_2 = \a_3$, we recover the half-BPS solution with geometry $AdS_3 \times S^3_+ \times S^3_- \times S^1$. Three more supersymmetric branches are obtained when any two of the parameters $\a_i$ are equal to $\nicefrac{1}{\m^2}$, each preserving $8$ supercharges. Finally, the solution with vanishing RR three-form, i.e. $\m = 0$, turns out to be non-supersymmetric.

The importance of these solutions lies in the fact that they provide continuous deformations of a geometry associated with a well-known intersecting brane configuration. They offer the possibility of investigating how the geometry, RR fluxes and supersymmetry change under the deformation, while retaining the integrable structure of the underlying bosonic $\sigma$-model. An interesting question for future investigation is whether this integrability extends to the complete Green--Schwarz superstring. Following the approach of \cite{Hoare:2025rtl} for the elliptic deformation of $AdS_3 \times S^3 \times T^4$, one could investigate the tree-level worldsheet S-matrix, including fermionic contributions, and examine its compatibility with the classical Yang--Baxter equation. Another interesting direction would be to explore whether the deformed backgrounds can arise as near-horizon limits of more general intersecting brane configurations. A natural starting point would be the computation of the corresponding Page charges, which could provide information about the underlying brane content. In this direction, the recent work \cite{Maurelli:2025ueo}, where deformed near-horizon geometries were obtained from configurations involving D1-, D3-, D5- and NS5-branes, could provide useful insights. Additionally, since the deformed backgrounds retain non-Abelian isometries, it would be interesting to apply non-Abelian T-duality and investigate the resulting type-IIA supergravity solutions. In particular, one could examine their relation to the non-Abelian T-dual backgrounds and classes of solutions studied in \cite{Lozano:2015bra,Lozano:2019emq}. Furthermore, it would be worthwhile to investigate the existence of supersymmetric D-brane giant gravitons in our deformed supersymmetric branches, extending the analysis of \cite{Prinsloo:2014dha} for the undeformed $AdS_3 \times S^3_+ \times S^3_- \times S^1$ geometry. Finally, a natural extension of the present work, which we intend to pursue in the near future, will be to generalise our construction to backgrounds supported by mixed NS--NS and RR three-form fluxes. Such an extension has recently been investigated for elliptic deformations of $AdS_3 \times S^3 \times T^4$ \cite{Meur:2026sue}.

\section*{Acknowledgements}

I would like to thank Giuseppe Casale and Konstantinos Sfetsos for useful discussions and insightful remarks. I am especially grateful to Elisama Pires for her long-standing support and encouragement.

\appendix
\section{The type--IIB solution on $AdS_3 \times S^3_+ \times S^3_- \times S^1$}
\label{sec:UndeformedSolution}

Here we summarise the field content of the type--IIB background on $AdS_3 \times S^3_+ \times S^3_- \times S^1$ supported by a RR three-form flux. This solution originates from the near-horizon limit of the D1-D5-D5 brane intersection, which is related to that of the NS1--NS5--NS5 \cite{Cowdall:1998bu} by S-duality.

For the geometry we will use the parametrisation of Sec. \ref{sec:Preliminaries} in terms of the coordinates $(T,U,V)$ and $(\Phi_\pm, X_\pm, Y_\pm)$. In particular, we make use of the frame \eqref{UndeformedFrame}, which is written in terms of the aforementioned coordinates as
\begin{equation}
 \begin{aligned}
  & \fe^0 = - \sinh(2V) \, dU - \cosh(2U) \cosh(2V) \, dT \, ,
  \\[5pt]
  & \fe^1 = dV - \sinh(2U) \, dT \, ,
  \\[5pt]
  & \fe^2 = \cosh(2V) \, dU + \cosh(2U) \, \sinh(2V) \, dT \, ,
  \\[5pt]
  & \fe^3 = \sin(2 Y_+) \, dX_+ - \cos(2 X_+) \cos(2 Y_+) \, d\Phi_+ \, ,
  \\[5pt]
  & \fe^4 = - dY_+ + \sin(2 X_+) \, d\Phi_+ \, ,
  \\[5pt]
  & \fe^5 = - \cos(2 Y_+) \, dX_+ - \cos(2 X_+) \sin(2 Y_+) \, d\Phi_+ \, .
 \end{aligned}
\end{equation}
The components $(\fe^6 , \, \fe^7 , \, \fe^8)$ of the second three-sphere are obtained by the previous last three by mapping $(X_+ , \, Y_+ , \, \Phi_+) \mapsto (X_- , \, Y_- , \, \Phi_-)$. We can write now the ten-dimensional geometry as
\begin{equation}
 \begin{aligned}
  ds^2 = & L^2 \left( - (\fe^0)^2 + (\fe^1)^2 + (\fe^2)^2 \right) 
 + \frac{L^2}{p^2} \left( (\fe^3)^2 + (\fe^4)^2 + (\fe^5)^2 \right)
 \\[5pt]
 & + \frac{L^2}{q^2} \left( (\fe^6)^2 + (\fe^7)^2 + (\fe^8)^2 \right)
 + d\om^2 \, ,
 \end{aligned}
\end{equation}
where the coordinate $\om$ parametrises the circle $S^1$.

A solution of the type--IIB supergravity can be found by supporting the above geometry with a RR three-form given by
\begin{equation}
\label{F3Undeformed}
 F_3 = 2 L^2 \left( \fe^{012} + \frac{1}{p^2} \, \fe^{345} + \frac{1}{q^2} \, \fe^{678} \right) \, .
\end{equation}
For convenience we adopted the notation $\fe^{a_1 \ldots a_k} = \fe^{a_1} \wedge \ldots \wedge \fe^{a_k}$.

The supergravity equations of motion impose a constraint on the parameters $p , \, q$ that characterise the radii of the two three-spheres. In particular
\begin{equation}
\label{radiiCond}
 p^2 + q^2 = 1 \, .
\end{equation}
This suggests that the $AdS_3$ and the two three-spheres can not have the same radius if we want to achieve a solution of the type--IIB equations of motion.

\section{Type--IIB supersymmetry conventions}
\label{sec:SUSYconventions}

In this Appendix we review the dilatino and gravitino variations for the type--IIB supergravity theories, following the conventions of \cite{Itsios:2023kma}. In particular, the dilatino equation amounts to an algebraic condition on the Killing spinor $\epsilon$, while the gravitino equation to a first-order differential equation. Each of them reads
\begin{subequations}
 \begin{align}
  & \d\l = \frac{1}{2} \slashed{\partial}\Phi \, \epsilon 
  - \frac{1}{24} \s_3 \, \slashed{H} \, \epsilon 
  + \frac{e^{\Phi}}{2} \left[ (i \s_2) \slashed{F}_1 
  + \frac{1}{12} \s_1 \slashed{F}_3 \right] \epsilon \, ,
  \label{DilatinoEq}
 \\[5pt]
  & \d\psi_\m = D_\m \epsilon 
  - \frac{1}{8} H_{\m\n\r} \, \s_3 \, \G^{\n\r} \, \epsilon 
  - \frac{e^{\Phi}}{8} \left[ (i \s_2) \slashed{F}_1
 + \frac{1}{6} \s_1 \slashed{F}_3 
 + \frac{1}{2 \cdot 5!} (i \s_2) \slashed{F}_5 \right] \G_\m \, \epsilon \, .
 \label{GravitinoEq}
 \end{align}
\end{subequations}
In the above expressions, the slash notation stands for contraction of the form components with antisymmetric products of the Dirac $\G$-matrices in ten dimensions, i.e. $\slashed{A}_n = A_{\m_1 \ldots \m_n} \, \G^{\m_1 \ldots \m_n}$. Similarly $\slashed{\partial} = \G^\m \, \partial_\m$. Moreover, the Pauli matrices $\s_i \, (i = 1,2,3)$ act on a doublet of Majorana-Weyl spinors
\begin{equation}
 \epsilon =
 \begin{pmatrix}
  \epsilon_+
  \\[5pt]
  \epsilon_-
 \end{pmatrix} \, .
\end{equation}
In type--IIB theories the Killing spinor $\epsilon$ satisfies the chirality condition
\begin{equation}
 \label{ChiralityCondition}
 \G^{0 \ldots 9} \, \epsilon = - \epsilon \, .
\end{equation}
Finally, the differential operator $D_{\m}$ is defined as
\begin{equation}
 D_{\m} = \partial_{\m} + \frac{1}{4} \slashed{\om}_{\m} \, ,
\end{equation}
where $\om_{\m} = e^c{}_\m \, \om_{cab}$ is the spin-connection, which is antisymmetric under the exchange of its last two indices.

\section{Supersymmetry constraints}
\label{sec:integrabilityOfGravitino}

In this Appendix, we elaborate on the integrability condition \eqref{IntegrabilityCondition} for the Killing spinor, in order to derive constraints that will allow us to infer whether supersymmetry is broken. It is crucial to note that in the absence of a RR three-form, i.e. when $\m = 0$, the dilatino equation is trivially satisfied, whereas when $\m \ne 0$ it imposes a projection condition on the Killing spinor $\e$. This suggests that the cases with $\m = 0$ and $\m \ne 0$ should be treated separately.

\subsubsection*{The $\m \ne 0$ case}

We will focus on the $AdS_3$ directions where eq. \eqref{IntegrabilityCondition} takes the form
\begin{equation}
 \label{IntegrabilityConditionAdS3}
 \G^{ab} \, \cF_{ab} \e = 0 \quad \Rightarrow \quad
 \left( \kappa_{(ab)} \mathbb{1} - \bB_{(ab)} \right) \epsilon = 0 \qquad \text{(No summation assumed)} \, ,
\end{equation}
where $(a,b) = \{ (0,1), \, (0,2) , \, (1,2) \}$. In particular, for the scalar parts $\kappa_{(ab)}$ and the matrices $\bB_{(ab)}$ we find
\begin{equation}
\label{kappaab}
 \begin{aligned}
  & \kappa_{(01)} = \frac{2 \a^2_3 - (\a_1 - \a_2)^2 - (\a_1 + \a_2) \a_3}{2 \a_1 \a_2 \a_3} \, ,
  \\[5pt]
  & \kappa_{(02)} = \frac{2 \a^2_1 - (\a_2 - \a_3)^2 - (\a_2 + \a_3) \a_1}{2 \a_1 \a_2 \a_3} \, ,
  \\[5pt]
  & \kappa_{(12)} = \frac{2 \a^2_2 - (\a_1 - \a_3)^2 - (\a_1 + \a_3) \a_2}{2 \a_1 \a_2 \a_3} \, ,
 \end{aligned}
\end{equation}
and
\begin{equation}
 \label{MatricesB}
 \begin{aligned}
  & \bB_{(01)} = \frac{1}{2} \Big( \om_{012} \left(\bX_1 - \bX_3 \right) 
  - \om_{102} \left( \bX_2 - \bX_3 \right)
  + \left( \bX_1 + \bX_2 \right) \left( \bX_0 - \bX_3 \right)
  + \left[ \bX_0 , \bX_3 \right] \Big) \, ,
  \\[5pt]
  & \bB_{(02)} = \frac{1}{2} \Big( \om_{012} \left(\bX_3 - \bX_1 \right) 
  + \om_{201} \left( \bX_2 - \bX_1 \right)
  + \left( \bX_2 + \bX_3 \right) \left( \bX_0 - \bX_1 \right)
  + \left[ \bX_0 , \bX_1 \right] \Big) \, ,
  \\[5pt]
  & \bB_{(12)} = \frac{1}{2} \Big( \om_{102} \left(\bX_2 - \bX_3 \right) 
  + \om_{201} \left( \bX_1 - \bX_2 \right)
  + \left( \bX_1 + \bX_3 \right) \left( \bX_0 - \bX_2 \right)
  + \left[ \bX_0 , \bX_2 \right] \Big) \, .
 \end{aligned}
\end{equation}
Acting with $\bB_{(ab)}$ on eq. \eqref{IntegrabilityConditionAdS3} once more we find
\begin{equation}
 \label{IntegrabilityConditionAdS3Sq}
 \left( \kappa^2_{(ab)} \mathbb{1} - \bB^2_{(ab)} \right) \epsilon = 0 \, .
\end{equation}
It is important to observe that the square of $\bB_{(ab)}$ can split into a scalar part proportional to the identity matrix and a non-scalar part represented in terms of a matrix $\bU$. More precisely
\begin{equation}
 \label{BSq}
 \bB^2_{(ab)} = \left( \kappa^2_{(ab)} - \zeta_{(ab)} \right) \mathbb{1} + \r_{(ab)} \bU \, ,
\end{equation}
where
\begin{equation}
 \label{rhosandzetas}
 \begin{aligned}
  & \zeta_{(01)} = 2 \, \frac{\left(1 - \m^2 \a_1\right) \left(1 - \m^2 \a_2\right)}{\a_1 \a_2} \, , \qquad\qquad \r_{(01)} = A_1 - A_2 = \frac{\a_1 - \a_2}{\sqrt{\a_1 \a_2 \a_3}} \, ,
  \\[5pt]
  & \zeta_{(02)} = 2 \, \frac{\left(1 - \m^2 \a_2\right) \left(1 - \m^2 \a_3\right)}{\a_2 \a_3} \, , \qquad\qquad \r_{(02)} = A_2 - A_3 = \frac{\a_2 - \a_3}{\sqrt{\a_1 \a_2 \a_3}} \, ,
  \\[5pt]
  & \zeta_{(12)} = 2 \, \frac{\left(1 - \m^2 \a_1\right) \left(1 - \m^2 \a_3\right)}{\a_1 \a_3} \, , \qquad\qquad \r_{(12)} = A_3 - A_1 = \frac{\a_3 - \a_1}{\sqrt{\a_1 \a_2 \a_3}} \, .
 \end{aligned}
\end{equation}
In order to derive the above expressions we have imposed eq. \eqref{solParams}. The matrix $\bU$ takes the simple form
\begin{equation}
 \label{matrixU}
 \bU = \bX_0 \bX_1 \bX_2 - \bX_0 \bX_1 \bX_3 + \bX_0 \bX_2 \bX_3 - \bX_1 \bX_2 \bX_3 \, .
\end{equation}
We can now rewrite eq. \eqref{IntegrabilityConditionAdS3Sq} using \eqref{BSq} as
\begin{equation}
 \label{IntegrabilityConditionAdS3SqSimp}
 \left( \zeta_{(ab)} - \r_{(ab)} \bU \right) \e = 0 \, .
\end{equation}
Observing that the three $\r_{(ab)}$ add up to zero, we find that the $\zeta_{(ab)}$ must satisfy the following constraint
\begin{equation}
 \label{integrabilityCond1}
 \zeta_{(01)} + \zeta_{(02)} + \zeta_{(12)} = 0 \, .
\end{equation}
Another combination of $\r_{(ab)}$ that will prove useful is the following
\begin{equation}
 \left( 1- \m^2 \a_3 \right) \r_{(01)} + \left( 1- \m^2 \a_1 \right) \r_{(02)} + \left( 1- \m^2 \a_2 \right) \r_{(12)} = 0 \, .
\end{equation}
This allows us to consider appropriate linear combinations of eq. \eqref{IntegrabilityConditionAdS3SqSimp} such that
\begin{equation}
 \begin{aligned}
  & \left( 1- \m^2 \a_3 \right) \zeta_{(01)} + \left( 1- \m^2 \a_1 \right) \zeta_{(02)} + \left( 1- \m^2 \a_2 \right) \zeta_{(12)} = 0 \quad \Rightarrow
  \\[5pt]
  & \left( \a_1 + \a_2 + \a_3 \right) \left( 1- \m^2 \a_1 \right) \left( 1- \m^2 \a_2 \right) \left( 1- \m^2 \a_3 \right) = 0 \, .
 \end{aligned}
\end{equation}
However, since all three $\a_i$ are positive, the above relation is satisfied if at least one of the $\a_i$ is equal to $\m^{-2}$. In this case, two of the $\zeta_{(ab)}$ vanish and therefore eq. \eqref{integrabilityCond1} implies that the remaining $\zeta_{(ab)}$ also vanishes. Now, the requirement that all $\zeta_{(ab)}$ are trivial can be met if at least two of the $\a_i$ are equal to $\m^{-2}$. This excludes the case of elliptic deformations where all three parameters $\a_i$ are different. Hence, the elliptic deformation is non-supersymmetric.

\subsubsection*{The $\m = 0$ case}

Unlike the $\m \ne 0$ case, the dilatino equation is now trivially satisfied and therefore does not introduce any projection condition on the Killing spinor. Therefore the integrability constraints (along $AdS_3$) take the form
\begin{equation}
 \label{IntegrabilityConditionAdS3m0}
 \G^{ab} \, \cF_{ab} \e = 0 \quad \Rightarrow \quad
 \theta_{(ab)} \Pi_+\epsilon + \left( \kappa_{(ab)} \mathbb{1} - \bB_{(ab)} \right) \Pi_- \epsilon = 0 \, ,
\end{equation}
where again we do not assume summation over the indices $a, \, b$ and we define the projection matrices $\Pi_\pm := \frac{1}{2}\left( \mathbb{1} \pm \mathbb{P} \right)$, with $\mathbb{P}$ as in eq. \eqref{SlashedRR}. Moreover, the matrices $\bB_{(ab)}$ are as in eq. \eqref{MatricesB} for $\bX_0 = 0$. However, for the scalar parts $\th_{(ab)}$ we find
\begin{equation}
 \begin{aligned}
  & \th_{(01)} = - \frac{(\a_1 - \a_2 + \a_3)(\a_1 - \a_2 - \a_3)}{2 \, \a_1 \a_2 \a_3} - \frac{\a_1 + \a_2 - \a_3}{\a_1 \a_2} \, ,
  \\[5pt]
  & \th_{(02)} = \frac{(\a_1 - \a_2 + \a_3)(\a_1 + \a_2 - \a_3)}{2 \, \a_1 \a_2 \a_3} + \frac{\a_1 - \a_2 - \a_3}{\a_2 \a_3} \, ,
  \\[5pt]
  & \th_{(12)} = - \frac{(\a_1 + \a_2 - \a_3)(\a_1 - \a_2 - \a_3)}{2 \, \a_1 \a_2 \a_3} - \frac{\a_1 - \a_2 + \a_3}{\a_1 \a_3} \, ,
 \end{aligned}
\end{equation}
and $\kappa_{(ab)}$ are still given by eq. \eqref{kappaab}.

Following a similar trick as in the $\m \ne 0$ case, we act on the conditions \eqref{IntegrabilityConditionAdS3m0} with $\left( \kappa_{(ab)} \mathbb{1} + \bB_{(ab)} \right) \Pi_-$ and make use of the fact that $\Pi_\pm$ commute with $\bB_{(ab)}$, as well as eq. \eqref{BSq}. This leads to
\begin{equation}
 \left( \zeta_{(ab)} - \r_{(ab)} \bU \right) \Pi_- \epsilon = 0 \, ,
\end{equation}
where $\bU$ is given by eq. \eqref{matrixU} for $\bX_0 = 0$, while the $\zeta_{(ab)}$ and $\rho_{(ab)}$ are taken from eq. \eqref{rhosandzetas} for $\m = 0$. The scalar parts $\rho_{(01)}$, $\rho_{(02)}$ and $\rho_{(12)}$ add up to zero, therefore the above equation implies
\begin{equation}
 \left( \zeta_{(01)} + \zeta_{(02)} + \zeta_{(12)} \right) \Pi_- \epsilon = 0 \qquad \Rightarrow \qquad
 \left( \a_1 + \a_2 + \a_3 \right) \Pi_- \epsilon = 0 \, .
\end{equation}
Since $\a_1 , \, \a_2 , \, \a_3 > 0$, this means that $\Pi_- \epsilon = 0$. Going back to eq. \eqref{IntegrabilityConditionAdS3m0} we should have
\begin{equation}
 \theta_{(ab)} \Pi_+\epsilon = 0 \, , \qquad (a,b) = \left\{ (0,1), (0,2), (1,2) \right\} \, .
\end{equation}
Focusing on the $(a, b) = (0, 1)$ component, the reality condition for the parameters $c_1 , \, c_2$ and $c_3$ in eq. \eqref{solParams} when $\m = 0$ implies that $\th_{(01)} < 0$. Therefore the above condition is only valid when $\e = 0$, suggesting that supersymmetry is completely broken when $\m = 0$. Similar conclusions can be reached from the other components in the last equation.

\section{Supersymmetric branches}
\label{sec:SupersymmetricBranches}

In this Appendix, we solve the Killing spinor equations \eqref{GravitinoAfterProjection} in the presence of a non-trivial RR three-form flux, i.e. when $\m \ne 0$, for the cases where two of the deformation parameters are equal. Therefore our analysis is reduced to the following three cases.

\subsection*{Branch I}

We begin with the case where $\a_1 = \a_2 = \nicefrac{1}{\m^2}$. This is consistent with the outcome from the integrability conditions discussed in Appendix \ref{sec:integrabilityOfGravitino}. In this case $c_1 = c_2 = 0$ and therefore the matrices $\bX_1$ and $\bX_2$ are trivial. Moreover, $c_3 = |\m| \sqrt{1 - \m^2 \, \a_3}$, which suggests that $\a_3$ is restricted in the interval $\left( 0 , \nicefrac{1}{\m^2} \right)$. Here we exclude the value $\nicefrac{1}{\m^2}$ as in this case all parameters $\a_i$ are equal and therefore the solution reduces to the undeformed case preserving $16$ supercharges.

At this point, we would like to impose the following projection condition on the spinor $\e$
\begin{equation}
 \widehat{\mathbb{P}} \e = - \e \, , \qquad 
 \widehat{\mathbb{P}} = \frac{1}{\m^2 \sqrt{\a_3}} \, \left( \bX_0 + \bX_3 \right) \, , \qquad 
 \big[ \widehat{\mathbb{P}} , \mathbb{P} \big] = 0 \, .
\end{equation}
This is a well-defined projection condition as $\widehat{\mathbb{P}}$ squares to the identity. Taking the above into account we can further simplify the gravitino equations \eqref{GravitinoAfterProjection}. Since $\e$ does not depend on the $S^1$ coordinate, we focus only on the $AdS_3$ and $S^3_\pm$ directions. Below we present its components on each three-dimensional subspace separately.

\no \textbf{The $AdS_3$ components.} For $a = 0,1,2$ eq. \eqref{GravitinoAfterProjection} gives respectively

\begin{equation}
 \label{AdS3KSeqs}
 \begin{gathered}
   \left( \sinh(2 V) \, \partial_U - \frac{\cosh(2 V)}{\cosh(2 U)} \, \partial_T - \cosh(2 V) \tanh(2 U) \, \partial_V \right) \e - s \, \G^{12} \s_1 \e = 0 \, ,
  \\[5pt]
   \partial_V \e + s \, \G^{02} \s_1 \e = 0 \, ,
  \\[5pt]
   \left( \cosh(2 V) \, \partial_U - \frac{\sinh(2 V)}{\cosh(2 U)} \, \partial_T - \sinh(2 V) \tanh(2 U) \, \partial_V \right) \e + \G^{01} \e = 0 \, .
 \end{gathered}
\end{equation}
The above equations can be easily integrated to
\begin{equation}
 \label{solKSAdS3}
 \e = \exp\left( - s \s_1 \G^{02} V \right) \, \exp\left( - \G^{01} U \right) \, \exp\left( - s \s_1 \G^{12} T \right) \e_0 \, ,
\end{equation}
where $s = \nicefrac{\m}{|\m|}$ and $\e_0$ is a spinor that depends on the rest of the coordinates.

\vskip 10pt

\no \textbf{The $S^3_+$ components.} Moving to the second equation from \eqref{GravitinoAfterProjection}, i.e. the one for the values $a = 3, 4, 5$, we find
\begin{equation}
 \label{S3pKSeqs}
 \begin{gathered}
   \left( \sin(2 Y_+) \partial_{X_+} - \cos(2 Y_+) \tan(2 X_+) \partial_{Y_+} - \frac{\cos(2 Y_+)}{\cos(2 X_+)} \partial_{\Phi_+} \right)\e - s \, \G^{45} \s_1 \e = 0 \, ,
  \\[5pt]
   \partial_{Y_+} \e - s \, \G^{35} \s_1 \e = 0 \, ,
  \\[5pt]
   \left( \cos(2 Y_+) \partial_{X_+} + \sin(2 Y_+) \tan(2 X_+) \partial_{Y_+} + \frac{\sin(2 Y_+)}{\cos(2 X_+)} \partial_{\Phi_+} \right)\e - \G^{34} \e = 0 \, .
 \end{gathered}
\end{equation}
In order to solve the above we need to take into account the solution \eqref{solKSAdS3}. The part of the Killing spinor $\e$ that depends on $(T, U, V)$ factors out and therefore eqs. \eqref{S3pKSeqs} can be applied directly to $\e_0$. Then one can easily recover the solution for $\e_0$ by observing that eqs. \eqref{AdS3KSeqs} map to \eqref{S3pKSeqs} after applying
\begin{equation}
 \begin{aligned}
  & V \mapsto i Y_+ \, , \qquad U \mapsto i X_+ \, , \qquad T \mapsto \Phi_+ \, ,
  \\[5pt]
 & \G^0 \mapsto i \G^3 \, , \qquad \G^1 \mapsto \G^4 \, , \qquad \G^2 \mapsto \G^5 \, .
 \end{aligned}
\end{equation}
The solution for $\e_0$ then reads
\begin{equation}
 \label{solKSS3p}
 \e_0 = \exp\left( s \s_1 \G^{35} Y_+ \right) \, \exp\left( \G^{34} X_+ \right) \, \exp\left( - s \s_1 \G^{45} \Phi_+ \right) \e_1 \, ,
\end{equation}
where now the spinor $\e_1$ depends on $(X_-, Y_-, \Phi_-)$.

\vskip 10pt

\no \textbf{The $S^3_-$ components.} The third equation from \eqref{GravitinoAfterProjection}, which corresponds to $a = 6, 7, 8$, gives

\begin{equation}
 \label{S3mKSeqs}
 \begin{gathered}
  \left( \sin(2 Y_-) \partial_{X_-} - \cos(2 Y_-) \tan(2 X_-) \partial_{Y_-} - \frac{\cos(2 Y_-)}{\cos(2 X_-)} \partial_{\Phi_-} \right) \e - s \, \G^{78} \s_1 \e = 0 \, ,
  \\[5pt]
  \partial_{Y_-} \e - s \, \G^{68} \s_1 \e = 0 \, ,
  \\[5pt]
   \left( \cos(2 Y_-) \partial_{X_-} + \sin(2 Y_-) \tan(2 X_-) \partial_{Y_-} + \frac{\sin(2 Y_-)}{\cos(2 X_-)} \partial_{\Phi_-} \right) \e - \G^{67} \e = 0 \, .
 \end{gathered}
\end{equation}
The above three equations are also valid for the spinor $\e_1$, due to the fact that the dependence on $(T, U, V)$ and $(X_+ , Y_+, \Phi_+)$ factors out. Moreover, eqs. \eqref{S3mKSeqs} can be obtained from \eqref{S3pKSeqs} after applying the map
\begin{equation}
 (X_+, Y_+, \Phi_+) \mapsto (X_-, Y_-, \Phi_-) \, , \qquad (\G^3, \G^4, \G^5) \mapsto (\G^6, \G^7, \G^8) \, .
\end{equation}
Therefore, the solution for $\e_1$ becomes
\begin{equation}
 \label{solKSS3m}
 \e_1 = \exp\left( s \s_1 \G^{68} Y_- \right) \, \exp\left( \G^{67} X_- \right) \, \exp\left( - s \s_1 \G^{78} \Phi_- \right) \eta\, ,
\end{equation}
with $\eta$ being a constant spinor.

To summarise, we obtained the solution for the gravitino equations \eqref{GravitinoAfterProjection}, which takes the form
\begin{equation}
 \begin{aligned}
  \e & = \exp\left( - s \s_1 \G^{02} V \right) \, \exp\left( - \G^{01} U \right) \, \exp\left( - s \s_1 \G^{12} T \right)
  \\[5pt]
  & \times \exp\left( s \s_1 \G^{35} Y_+ \right) \, \exp\left( \G^{34} X_+ \right) \, \exp\left( - s \s_1 \G^{45} \Phi_+ \right)
  \\[5pt]
  & \times \exp\left( s \s_1 \G^{68} Y_- \right) \, \exp\left( \G^{67} X_- \right) \, \exp\left( - s \s_1 \G^{78} \Phi_- \right) \eta \, ,
 \end{aligned}
\end{equation}
where $\eta$ is a constant spinor satisfying the projections $\mathbb{P} \eta = - \eta$ and $\widehat{\mathbb{P}} \eta = - \eta$. Hence the branch with $\a_1 = \a_2 = \nicefrac{1}{\m^2}$ and $0 < \a_3 < \nicefrac{1}{\m^2}$ preserves $8$ supercharges.

\subsection*{Branch II}

A second class of deformations that preserve supersymmetry can be obtained by fixing $\a_1 = \a_3 = \m^{-2}$. This means that $c_1 = c_3 = 0$, which in turn implies $\bX_1 = \bX_3 = 0$. As for $c_2$ we find $c_2 = |\m| \sqrt{\m^2 \a_2 - 1}$ restricting $\a_2$ in the interval $\left( \nicefrac{1}{\m^2} , +\infty \right)$. The value $\nicefrac{1}{\m^2}$ is not included in the interval, as it corresponds to the undeformed solution preserving $16$ supercharges.

The gravitino equations in this case can be solved by imposing the projection
\begin{equation}
 \widehat{\mathbb{P}} \e = - \e \, , \qquad 
 \widehat{\mathbb{P}} = \frac{1}{\m^2 \sqrt{\a_2}} \, \left( \bX_0 + \bX_2 \right) \, , \qquad
 \widehat{\mathbb{P}}^2 = \mathbb{1} \, , \qquad
 \big[ \widehat{\mathbb{P}} , \mathbb{P} \big] = 0 \, .
\end{equation}
Instead of solving the gravitino equations from scratch, we observe that these can be obtained from the ones for Branch I using the map
\begin{equation}
 \left( \G^1 , \G^4 , \G^7 \right) \mapsto - s \, \s_1 \, \left( \G^1 , \G^4 , \G^7 \right) \, .
\end{equation}
Consequently, the Killing spinor in this case reads
\begin{equation}
 \begin{aligned}
  \e & = \exp\left( - s \s_1 \G^{02} V \right) \, \exp\left( s \s_1 \G^{01} U \right) \, \exp\left( \G^{12} T \right)
  \\[5pt]
  & \times \exp\left( s \s_1 \G^{35} Y_+ \right) \, \exp\left( - s \s_1 \G^{34} X_+ \right) \, \exp\left( \G^{45} \Phi_+ \right)
  \\[5pt]
  & \times \exp\left( s \s_1 \G^{68} Y_- \right) \, \exp\left( - s \s_1 \G^{67} X_- \right) \, \exp\left( \G^{78} \Phi_- \right) \eta \, ,
 \end{aligned}
\end{equation}
where $\eta$ is a constant spinor satisfying the conditions $\mathbb{P} \eta = - \eta$ and $\widehat{\mathbb{P}} \eta = - \eta$. Therefore, the branch with $\a_1 = \a_3 = \nicefrac{1}{\m^2}$ and $\a_2 > \nicefrac{1}{\m^2}$ preserves $8$ supercharges.

\subsection*{Branch III}

Finally, a third family of supersymmetric solutions can be obtained by taking $\a_2 = \a_3 = \nicefrac{1}{\m^2}$. Now $c_2 = c_3 = 0$, while $c_1 = |\m| \sqrt{1 - \m^2 \, \a_1}$ with $\a_1 \in \left( 0 , \nicefrac{1}{\m^2} \right)$. We again exclude the value $\nicefrac{1}{\m^2}$ since in this case the background reduces to the undeformed one with $16$ supercharges. This choice also implies that the matrices $\bX_2$ and $\bX_3$ are trivial.

Moving to the gravitino equations, one can obtain a solution by imposing the projection condition below
\begin{equation}
 \widehat{\mathbb{P}} \e = - \e \, , \qquad 
 \widehat{\mathbb{P}} = \frac{1}{\m^2 \sqrt{\a_1}} \, \left( \bX_0 + \bX_1 \right) \, , \qquad
 \widehat{\mathbb{P}}^2 = \mathbb{1} \, , \qquad 
 \big[ \widehat{\mathbb{P}} , \mathbb{P} \big] = 0 \, .
\end{equation}
The gravitino equations can again be obtained from those of Branches I and II by an appropriate mapping of the $\G$-matrices. For example, starting from Branch II, we apply the transformation
\begin{equation}
 \left( \G^2 , \G^5 , \G^8 \right) \mapsto - s \, \s_1 \, \left( \G^2 , \G^5 , \G^8 \right) \, .
\end{equation}
The corresponding Killing spinor is then given by
\begin{equation}
 \begin{aligned}
  \e & = \exp\left( \G^{02} V \right) \, \exp\left( s \s_1 \G^{01} U \right) \, \exp\left( - s \s_1 \G^{12} T \right)
  \\[5pt]
  & \times \exp\left( - \G^{35} Y_+ \right) \, \exp\left( - s \s_1 \G^{34} X_+ \right) \, \exp\left( - s \s_1 \G^{45} \Phi_+ \right)
  \\[5pt]
  & \times \exp\left( - \G^{68} Y_- \right) \, \exp\left( - s \s_1 \G^{67} X_- \right) \, \exp\left( - s \s_1 \G^{78} \Phi_- \right) \eta \, ,
 \end{aligned}
\end{equation}
where, as before, $\eta$ is a constant spinor satisfying $\mathbb{P} \eta = - \eta$ and $\widehat{\mathbb{P}} \eta = - \eta$. As in the previous two cases, this branch also preserves $8$ supercharges.



\end{document}